\documentclass[11pt,letterpaper]{article}
\usepackage[margin=1in]{geometry}
\usepackage[T1]{fontenc}
\usepackage{lmodern,microtype}
\usepackage{amsmath,amssymb,amsthm,mathtools}
\usepackage{enumitem,booktabs,tikz,float,flafter,needspace}
\usepackage{xcolor,caption,titlesec}
\usepackage{tcolorbox}
\tcbuselibrary{breakable,skins}
\definecolor{linkblue}{RGB}{28,65,100}
\usepackage[colorlinks=true,linkcolor=linkblue,citecolor=linkblue,
 urlcolor=linkblue,pdfauthor={Mohammad Hajiaghayi},
 pdftitle={From Steiner Forest to Steiner Tree: Breaking the ln 4 Barrier}]{hyperref}
\setlist{itemsep=2pt,topsep=5pt,parsep=0pt,leftmargin=1.8em}
\titlespacing*{\section}{0pt}{12pt plus 3pt minus 2pt}{6pt plus 1pt}
\titlespacing*{\subsection}{0pt}{9pt plus 2pt minus 1pt}{4pt plus 1pt}
\titlespacing*{\paragraph}{0pt}{7pt plus 2pt minus 1pt}{.6em}
\allowdisplaybreaks[1]
\newtheoremstyle{paper}{6pt plus 2pt minus 2pt}{6pt plus 2pt minus 2pt}
 {\itshape}{}{\bfseries}{.}{.5em}{}
\theoremstyle{paper}
\newtheorem{theorem}{Theorem}[section]
\newtheorem{lemma}[theorem]{Lemma}
\newtheorem{proposition}[theorem]{Proposition}

\theoremstyle{definition}

\newcommand{\OPT}{\operatorname{OPT}}

\renewenvironment{abstract}{%
 \begin{center}\bfseries Abstract\end{center}%
 \begin{list}{}{\setlength{\leftmargin}{.05\textwidth}%
 \setlength{\rightmargin}{.05\textwidth}}\item\relax\normalfont
}{\end{list}\par}
\makeatletter
\renewcommand{\maketitle}{%
 \begin{center}
 {\LARGE\bfseries\@title\par}\vspace{10pt}
 {\normalsize\begin{tabular}[t]{c}\@author\end{tabular}\par}
 \end{center}\vspace{5pt}}
\makeatother
\newcounter{paperalgorithm}
\newenvironment{paperalgorithm}[2]{%
 \Needspace{9\baselineskip}%
 \refstepcounter{paperalgorithm}\label{#2}
 \begin{tcolorbox}[enhanced,breakable,frame hidden,
 colback=white,colbacktitle=white,coltitle=black,
 left=0pt,right=0pt,top=5pt,bottom=5pt,
 boxsep=0pt,before skip=10pt,after skip=10pt,
 fonttitle=\bfseries,
 title={Algorithm~\thepaperalgorithm: #1},
 title after break={Algorithm~\thepaperalgorithm: #1 (continued)},
 overlay unbroken={\draw[line width=.5pt] (frame.north west)--(frame.north east);
                   \draw[line width=.5pt] (frame.south west)--(frame.south east);},
 overlay first={\draw[line width=.5pt] (frame.north west)--(frame.north east);},
 overlay middle={\draw[line width=.5pt] (frame.north west)--(frame.north east);},
 overlay last={\draw[line width=.5pt] (frame.north west)--(frame.north east);
               \draw[line width=.5pt] (frame.south west)--(frame.south east);}]
 \setlength{\parindent}{0pt}
 \interlinepenalty=10000
}{\end{tcolorbox}}

\author{
Ilya Hajiaghayi\\
\href{mailto:ihajiaghayi@gmail.com}{ihajiaghayi@gmail.com}
\and
Mohammad Hajiaghayi\\
\href{mailto:hajiaghayi@gmail.com}{hajiaghayi@gmail.com}
}

\title{From Steiner Forest to Steiner Tree:\\Breaking the $\ln 4$ Barrier}

\begin{document}
\maketitle

\begin{abstract}
For an absolute constant $\varepsilon_0>0$, we give a deterministic
polynomial-time $(\ln 4-\varepsilon_0)$-approximation algorithm for the
undirected Steiner tree problem. This improves the $\ln 4$ benchmark established by
Byrka, Grandoni, Rothvo\ss, and Sanit\`a at STOC 2010, more than sixteen
years ago. The proof is inspired by the recent Steiner-forest breakthroughs
of Ahmadi, Gholami, Hajiaghayi, Jabbarzade, and Mahdavi (FOCS 2025).
We combine local optimality with an explicit accounting of future exchanges.

Our algorithm uses adaptive witness trees: a surviving terminal connection
may change an endpoint when another connection disappears. We subtract a
term that anticipates the resulting saving from the harmonic potential and
adjust link prices while preserving their total. A simultaneous exchange
lemma shows that every discount remains valid throughout local search.
To obtain a uniform improvement, we show that either disjoint changes
give an immediate gain or the discounts save a constant fraction of the
component cost. The required packing loses no factor depending on component
depth. Bounded-component local search converts this saving into the
approximation guarantee.
\end{abstract}

\section{Introduction}
\label{sec:introduction}

The Steiner tree problem asks for a minimum-cost connected subgraph spanning a
specified set of terminals in a finite simple undirected graph with nonnegative
rational edge costs. We allow the empty, zero-cost solution when there are no
terminals. Additional vertices may be
used to connect the terminals more cheaply. This freedom distinguishes Steiner
tree from the minimum spanning tree problem and makes the interaction between
local connections central to its approximation algorithms.

For every fixed positive accuracy $\delta$, Byrka, Grandoni, Rothvo\ss, and
Sanit\`a introduced in 2010 an approximation algorithm with factor
$\ln 4+\delta$~\cite{bgrs2010,bgrs}. Their iterative rounding analysis made $\ln 4$ the
benchmark for the problem. Subsequent work developed its connection with
component relaxations and witness trees~\cite{gorz}. Traub and Zenklusen gave
a particularly direct non-oblivious local-search interpretation: a harmonic
potential assigns prices to links in a tree on the terminals and pays for the
links removed when a new component is inserted~\cite{tzjournal}. The central question
is whether the structure discarded by this harmonic accounting can yield a
uniform improvement.

We improve the approximation factor below $\ln4$ by an absolute constant,
more than sixteen years after the STOC 2010 result. The emphasis is on
showing that this benchmark is not tight through a complete, economical
argument.

\begin{theorem}\label{thm:main}
There is an absolute constant $\varepsilon_0>0$ for which the Steiner tree
problem in undirected graphs with nonnegative rational edge costs admits a
deterministic polynomial-time approximation algorithm with factor
\[
                         \ln 4-\varepsilon_0.
\]
\end{theorem}

Section~\ref{sec:algorithm} proves the explicit value
$\varepsilon_0=3\cdot10^{-6}$. Thus the guarantee holds with any fixed
saving $\varepsilon\in(0,3\cdot10^{-6}]$.

The proof gives a component initialization whose potential is at most
$(\ln 4-1/300000)$ times its cost. The simultaneous exchange argument preserves
this saving throughout local search; the bounded-component restriction and
stopping tolerance leave the constant in Theorem~\ref{thm:main}. The algorithm
enumerates components with an absolute, very large bound on their number of
terminals. Its running time is polynomial in the binary input length, with a
correspondingly large constant exponent.

The conceptual starting point is the recent progress on Steiner forest.
Ahmadi, Gholami, Hajiaghayi, Jabbarzade, and Mahdavi broke its factor-two
barrier~\cite{sf}, and a follow-up by Gupta and Traub subsequently obtained a
$1.994$-approximation~\cite{gt}. These works exploit structural information
and carefully account for the benefits and costs of adding and contracting connections.
For Steiner tree, all terminals already belong to one connected solution;
the remaining difficulty is to account for the way several terminal
connections share component edges. We adapt this exchange-accounting principle
to the witness-tree framework of Byrka et al. and Traub--Zenklusen. The forest
results supply the conceptual inspiration, while the component representation,
harmonic potential, and local-search comparison come from the direct
Steiner-tree framework.

Our main change is to make the witness tree adaptive. A link on the terminals
certifies a connection, and its route through a component determines its
harmonic price. When another link disappears, the surviving link may be able
to change an endpoint along a retained connection. That change can release
additional potential. We identify a local configuration in which this saving
can be anticipated safely, even though an exchange may delete many links at
once and earlier exchanges may already have changed other routes.

The difficulty is to turn a possible future saving into a discount that is
valid throughout the search. We subtract a small amount from the potential
and adjust the prices of a designated set of links.
The sum of all link prices remains the total cost of the used component edges.
If the distinguished link is
deleted, one of three local changes pays the additional amount in its price. If a designated link
disappears earlier, its price adjustment pays for removing the discount term.
A single orientation of the proposed remaining forest makes all necessary
changes to the deletion set compatible. This yields an exchange inequality
for the prices of the original proposed deletions, even when the implemented
exchange uses different deletions.

To prove a uniform saving, we compare alternative witness trees at a few fixed
loads. Their overlapping changes form paths in the tree of maximal
chosen-child paths. Alternating along these paths selects disjoint changes
without a loss depending on the height of the component. If these elementary
changes offer little improvement, their inequalities force a positive total
discount. This alternative between immediate improvement and a guaranteed
discount is the source of the constant below $\ln 4$.

\section{Our Approach and Techniques}
\label{sec:approach}

We first explain the exchange inequality that the algorithm needs, then the
local construction that supplies it, and finally why it saves a constant
fraction of the component cost. All random choices in this explanation belong to the analysis;
the algorithm searches the finite family of component initializations
deterministically.

\paragraph{Connectivity and harmonic prices.}
A component is a tree whose leaves are distinct terminals. We work with
separate copies of components, each with a realization in the input graph.
The current solution is represented by a tree $S$ on all terminals. We call
its edges \emph{terminal links}; each link is routed along the unique path
between its endpoints in one component copy. The union of these paths connects
all terminals. Its cost in the input graph is at most the total cost $F$ of
the component edges used by at least one link, since different copies may
realize the same input edge.

For a component edge $e$, let $c_e$ be its cost and let $m_e$ be the number of
current links using it. For a terminal link $f$, let $P_f$ be its path in its
component. For each nonnegative integer $j$, write $H_j$ for the $j$th harmonic
number, taking the zeroth harmonic number to be zero. Define the harmonic
potential and the ordinary link prices by
\[
 \Phi=\sum_e c_eH_{m_e},
 \qquad
 w(f)=\sum_{e\in P_f}\frac{c_e}{m_e}.
\]
The first definition weights an edge by the harmonic number of its load; the
second divides its cost equally among the links using it. Consequently
\[
                         \sum_{f\in S}w(f)=F.
\]
Each used edge contributes its cost once because its equal shares are summed
over exactly its users. Deleting links releases at least their total ordinary
price: as users disappear, the successive reciprocal loads can only increase.
When at least two users disappear from the same edge, the decrease is larger
than the sum of their original shares. We will use this excess as well as
changes to the surviving paths.

The usual harmonic analysis roots a binary component at one of its terminals
and chooses one child at each internal vertex. A vertex's representative is
the terminal reached by following chosen children. Joining the representatives
of the two child subtrees at every internal vertex, together with one link
from the root terminal to its child's representative, gives a terminal tree.
Independent fair child choices give expected potential at
most $\ln 4$ times the component cost~\cite{bgrs,tzjournal}. Our task is to improve
the initial potential while keeping an exchange inequality that remains valid
after arbitrary earlier updates.

\paragraph{Anticipating a saving without changing the total price.}
At a selected branch, choose a distinguished terminal link, a designated set of links
containing it, and a nonnegative amount. Subtract the amount divided by the
size of the set from the potential. Add the full amount to the distinguished link's
price and subtract an equal share from the price of every link in the
designated set. Let $\Psi$ and $\pi(f)$ denote the resulting potential and link
prices. Then
\[
                          \sum_{f\in S}\pi(f)=F.
\]
For each selected branch the added amount and its distributed subtractions
cancel, so the ordinary price identity is preserved. Individual prices may
be negative; the algorithm and exchange comparison use their signed values.

A discount term stays active while all its designated links survive. If a
proposed exchange deletes any of them, the term is removed. The price
subtraction on even one such link pays for losing the discount. Deleting the
distinguished link creates an additional obligation: its full amount must be paid
by the harmonic decrease or by an accompanying change of routes. The
construction in Section~\ref{sec:discount} chooses an amount that all relevant
cases can support.

\begin{figure}[H]
\centering
\begin{tikzpicture}[
  x=1cm,y=1cm,
  terminal/.style={circle,draw=black,fill=white,inner sep=1.8pt},
  internal/.style={circle,fill=black,inner sep=1.5pt},
  component/.style={draw=black!55,line width=.65pt},
  chosen/.style={draw=blue!60!black,line width=1.25pt},
  link/.style={draw=black,line width=.85pt},
  slid/.style={draw=blue!60!black,line width=1pt,densely dashed}
]
\node at (2.8,4.15) {Component paths};
\node at (9.85,4.15) {Terminal links};
\coordinate (u) at (3.1,2.8);
\coordinate (v) at (1.8,1.75);
\coordinate (w) at (4.4,1.75);
\coordinate (a) at (.9,.4);
\coordinate (b) at (2.7,.4);
\coordinate (g) at (3.5,.4);
\coordinate (z) at (5.3,.4);
\coordinate (r) at (.35,3.6);
\draw[component] (r)--(3.1,3.6)--(u);
\draw[chosen] (u)--(v);
\draw[component] (u)--(w);
\draw[chosen] (v)--node[left=3pt] {$A$}(a);
\draw[component] (v)--node[right=3pt] {$B$}(b);
\draw[chosen] (w)--node[left=3pt] {$C$}(g);
\draw[component] (w)--node[right=3pt] {$D'$}(z);
\node[internal,label=right:$u$] at (u) {};
\node[internal,label=above left:$v$] at (v) {};
\node[internal,label=above right:$w$] at (w) {};
\node[terminal,label=below:$\alpha$] at (a) {};
\node[terminal,label=below:$\beta$] at (b) {};
\node[terminal,label=below:$\gamma$] at (g) {};
\node[terminal,label=below:$\zeta$] at (z) {};
\node[terminal,label=left:$\rho$] at (r) {};
\node[align=center] at (2.85,-.65) {Thick paths follow\\chosen children.};
\coordinate (rr) at (8,3.5);
\coordinate (aa) at (8,1.9);
\coordinate (bb) at (7.3,.4);
\coordinate (gg) at (11,1.9);
\coordinate (zz) at (12.3,.4);
\draw[link] (rr)--node[left=3pt] {$E$}(aa);
\draw[link,line width=1.25pt] (aa)--node[below=3pt] {$U$}(gg);
\draw[link] (aa)--node[left=3pt] {$V$}(bb);
\draw[link] (gg)--node[right=3pt] {$W$}(zz);
\draw[slid] (rr) to[out=0,in=90] (gg);
\node[terminal,label=left:$\rho$] at (rr) {};
\node[terminal,label=left:$\alpha$] at (aa) {};
\node[terminal,label=below:$\beta$] at (bb) {};
\node[terminal,label=right:$\gamma$] at (gg) {};
\node[terminal,label=below:$\zeta$] at (zz) {};
\node[align=center] at (9.8,-.65) {Dashed link: $E$ after\\the endpoint change.};
\end{tikzpicture}
\caption{The local configuration at incoming load one. The chosen child of
$u$ is $v$; both children are internal in the picture. Each component path
is drawn as one segment. The right panel shows the terminal links and the
endpoint change of $E$ along $U$. If $V$ is proposed for deletion, deleting
$E$ or $U$ as well gives excess harmonic decrease on $A$.
If $E,U$ survive, a surviving $W$ permits the displayed endpoint change;
a proposed deletion of $W$ instead permits restoring one of $V,W$ and
deleting $U$. The orientation of the entire proposed remaining forest
determines which link to restore.}
\label{fig:local-exchange}
\end{figure}
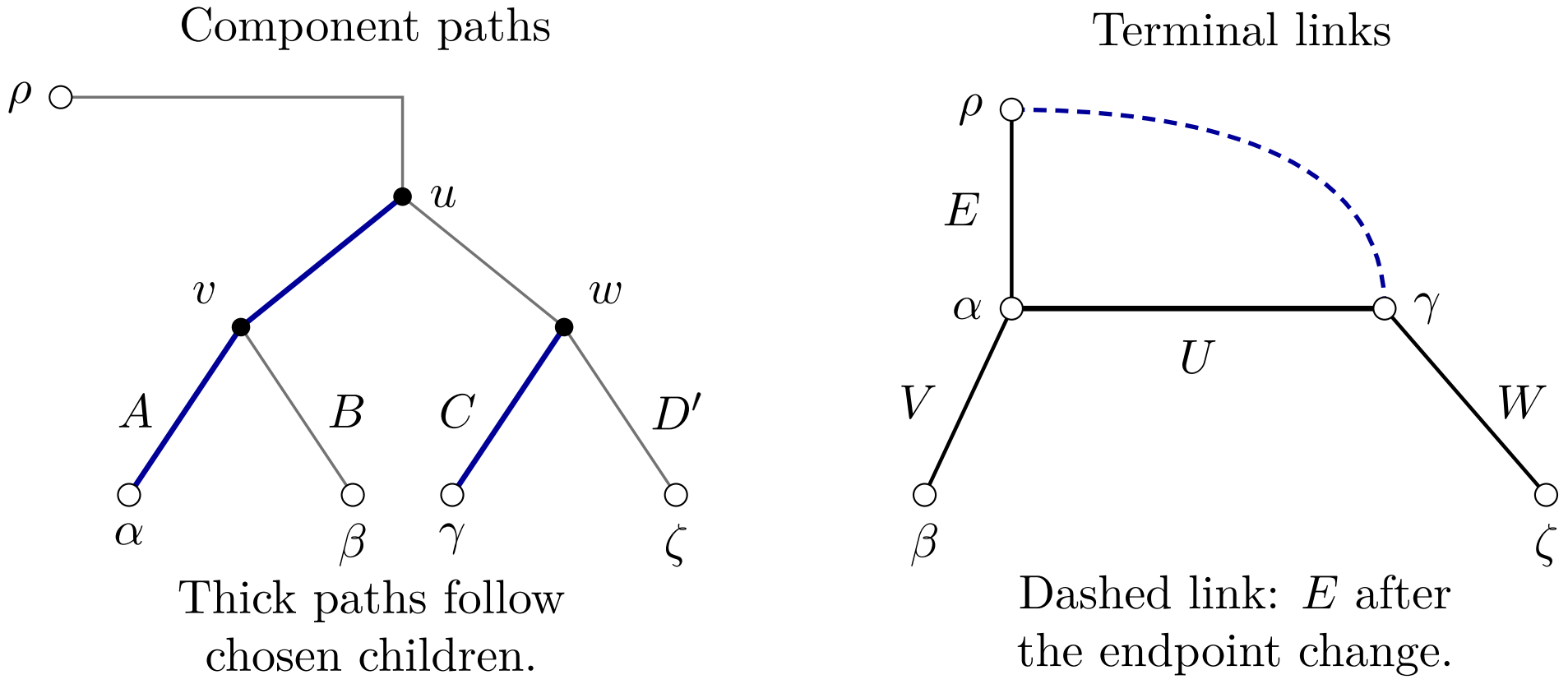

\paragraph{Three ways to pay the additional price.}
The local geometry is shown in Figure~\ref{fig:local-exchange}. The link $E$
enters from outside the displayed branch; $U$ joins its two child subtrees;
and $V$ and $W$ join the two child subtrees of the left and right child,
respectively. The left child is chosen, and $V$ is the distinguished link. The right
child may be a leaf, in which case $W$ is absent. Suppose the proposed exchange
deletes $V$.

\begin{enumerate}
\item If $E$ or $U$ is also deleted, the shared path toward the left
representative loses at least two users. The resulting excess harmonic
decrease pays the additional amount.
\item If $E$ and $U$ survive, and $W$ survives or is absent, move the inner
endpoint of $E$ from the left representative to the right representative
along $U$. The retained connector preserves the terminal tree. The change
of its route releases enough potential to pay the additional amount.
\item If $E$ and $U$ survive but $W$ is also proposed for deletion, restore
one of $V$ and $W$ and delete $U$ instead. Orient the entire proposed remaining
forest toward its attachment terminals in the new component. The direction
of $U$ determines which child link to restore. This common orientation makes
all such replacements compatible, and their potential decrease pays the
additional amounts.
\end{enumerate}

The third case is essential: independently choosing the cheaper replacement
at every branch need not preserve connectivity. Section~\ref{sec:exchange}
uses the common orientation to obtain a spanning tree after all replacements
and endpoint changes.

Let $D$ be the original proposed set of deleted links. Let
$\Psi_{\mathrm{old}}$ be the potential before the exchange and let
$\Psi_{\mathrm{retained}}$ be the potential of the old components after the
changes, before the new component is inserted. The resulting inequality is
\[
 \Psi_{\mathrm{old}}-\Psi_{\mathrm{retained}}
                  \ge \sum_{f\in D}\pi(f).
\]
The three cases pay every ordinary price and additional amount, while each
removed discount term costs no more than the price subtractions on its
proposed deleted links. The right-hand side refers to the original proposal,
even when the third case changes the deletions. This is the form needed by
the comparison with an optimum solution.

\paragraph{Making a discount valid after earlier exchanges.}
Potential savings depend on the current loads, so a favorable calculation at
insertion is not enough. For each selected branch, we designate the links
that fix the incidences on the first twelve edges of four relevant paths.
At most 52 links suffice. As long as they all survive, those initial loads
remain unchanged. For the parts of the paths beyond the protected prefixes,
we subtract their entire cost from the allowable amount at insertion.
This reservation bounds the effect of every later loss of users there.

We also separate the chosen branches geometrically. The component edges
partition into maximal paths that follow chosen children, each beginning at
the root or an unchosen child edge. Call these paths \emph{chains}. Each
nonroot chain has as parent the chain containing the edge immediately above
its first edge; this defines a rooted tree of chains. A selected branch uses
at most its starting chain, two child chains, and one grandchild chain.
Restricting their starting chains to one depth class modulo three makes the
supports disjoint; the best of the three classes retains at least one third
of the total available discount. Sections~\ref{sec:discount} and~\ref{sec:exchange}
prove that the designated incidences and this separation persist under the
allowed exchanges.

\paragraph{A uniform saving from comparisons at fixed loads.}
The remaining question is whether enough positive amounts always exist.
Fix a positive-cost component $T$, and write $c(T)$ for its edge cost. Let
$\Delta$ be the difference between $\ln4$ and the smallest initial potential
per unit cost among the permitted initializations of $T$. A small value of
$\Delta$ forces elementary changes to the chosen-child routing to have small
total gain. Otherwise those changes themselves provide a better
initialization.

The useful comparisons are made at fixed incoming loads, considering only
changes with positive gain. Each elementary change uses a pair of adjacent
chains. At a fixed load, a chain appears at
most once on the continuing side and once as a child chain. The graph formed
by these pairs is therefore a collection of paths in the tree of chains.
Alternating edges on each path gives two matchings, and the better matching
contains at least half of its total nonnegative gain. Thus disjoint changes
can realize a constant fraction of the gain, independently of the height of
$T$; Figure~\ref{fig:chain-packing} illustrates this selection.

We apply these comparisons at incoming loads one, two, four, and five, together
with a simple transfer at load four. Their inequalities control the error
terms in the local discount formula. Averaging over the two choices at a branch
then makes its positive contribution proportional to nearby edge costs. Edges
close to the root already have a deficit from the full harmonic sum and hence
can carry little cost when $\Delta$ is small. Almost all remaining cost
contributes to the discounts. The cost reserved for the path tails decreases
geometrically with the prefix length. Combining these facts in
Sections~\ref{sec:premium} and~\ref{sec:uniform} gives an initial potential
at most $(\ln4-1/300000)c(T)$.

\paragraph{From the component bound to a deterministic algorithm.}
The local search considers components on a fixed bounded number of terminals,
together with proposed deletions from the current terminal tree. It compares
the total signed price of those deletions with the best permitted initial
potential of the new component. A sufficiently profitable proposal is
implemented using the exchange inequality. The corrected potential remains
between one half of the used component cost and a harmonic multiple of that
cost, so the relative improvement threshold gives a polynomial bound on the
number of updates.

At termination, the classical component restriction bound
\cite{bd,tzjournal} provides a collection of bounded-size components whose total cost is
arbitrarily close to the optimum. A grouped exchange between terminal trees
partitions the current links among those comparison components. Summing their
stopping inequalities uses every current link price exactly once. Exact price
conservation then bounds the current cost by the total initial potential of
the comparison components, together with the stopping tolerance. The choices
in Section~\ref{sec:algorithm} leave a saving of $3\cdot10^{-6}$ below $\ln4$.
Each search ranges over finitely many labeled trees, child choices, and
deletion sets of constant size. This enumeration supplies the deterministic
algorithm used in Theorem~\ref{thm:main}.

\section{Related work}\label{sec:related}

\paragraph{The recent advances on Steiner forest.}
The conceptual starting point of this work is the breakthrough of
Ahmadi, Gholami, Hajiaghayi, Jabbarzade, and Mahdavi~\cite{sf}, who gave
a deterministic \((2-10^{-11})\)-approximation for Steiner forest.
Their analysis combines local improvements to a primal--dual growth
process with structural consequences of local optimality. A further
connection and contraction step handles the demand configurations for
which those consequences alone do not provide the required saving.
Gupta and Traub~\cite{gt} simplified and extended this approach to obtain
a 1.994-approximation. Their analysis makes the gain from a collection
of contractions explicit and identifies edges that can be removed from
a comparison optimum after the selected connections are contracted.
These ideas motivate our use of local inequalities together with an
additional exchange whose saving is accounted for explicitly.
The transfer is at the level of this proof principle: our maintained
objects and exchange operations belong to the Steiner-tree witness
framework.

\paragraph{The direct Steiner-tree framework.}
For every fixed positive accuracy \(\delta\),
Byrka et al.~\cite{bgrs2010,bgrs} obtained a
\((\ln4+\delta)\)-approximation by iterative randomized rounding of a
component-based relaxation. The result first appeared at STOC~2010; their algorithm
also admits derandomization. Their analysis introduced an auxiliary
terminal spanning tree and associated witness sets that determine when
edges of a comparison tree can be deleted.
Goemans, Olver, Rothvo{\ss}, and Zenklusen~\cite{gorz} gave a deterministic
rounding analysis with a matching \(\ln4\) upper bound on the integrality
gap of the hypergraphic relaxation. Harmonic functions of witness-set
cardinalities play a central role in their potential.
Traub and Zenklusen~\cite{tz,tzjournal} subsequently obtained the same
approximation guarantee by non-oblivious local search. Their algorithm
maintains witnesses, shares edge costs among them, and measures progress
by a harmonic potential. This is the direct algorithmic framework for
our result. Our modification concerns the additional terms in that
potential and the simultaneous exchanges that justify them after
earlier changes to the current witness tree.

\paragraph{Restriction and exchange.}
Restricting attention to components with a bounded number of terminals
is a classical step in Steiner-tree approximation. We use the
restriction bound in the form of
Traub and Zenklusen~\cite[Theorem~7.1]{tzjournal}; Borchers and
Du~\cite{bd} determined the exact restriction ratios.
For each fixed component size, all component representations and initial
witnesses needed here can be enumerated.
The comparison at a local optimum uses the block exchange property
stated in~\cite[Lemma~7.6]{tzjournal}. We include its graphic proof to
explain why the partitioned comparison remains valid for our signed
link prices.

\paragraph{Accounting through a residual optimum.}
The related prize-collecting work of Ahmadi et al. gives another useful
perspective on the forest inspiration. Their analyses for
prize-collecting Steiner forest~\cite{pcsf} and prize-collecting
Steiner tree~\cite{pcst} identify parts of a comparison solution that
can be removed while preserving the requirements of a residual
instance. The resulting reduction in the comparison cost accounts for
terms that arise in another branch of the algorithm.
Their extension to submodular penalties~\cite{sub} also tracks the
change in the residual penalty function.
In the present proof, a discount is justified by specified future link
deletions. Its validity is maintained by an explicit invariant, and the
exchange lemma determines when the corresponding term must be removed.

\paragraph{Refining witness constructions.}
Hyatt-Denesik, Jabal Ameli, and Sanit\`a~\cite{hjs2026} study the
optimization of witness trees and obtain stronger guarantees in
restricted settings. Their work underscores the role of witness
structure in Steiner-tree and augmentation algorithms.
Our improvement applies to arbitrary nonnegative edge costs and uses
the interaction between the potential and subsequent exchanges.
The analysis does not require a tightness assertion for the
\(\ln4\) bound on a single static witness construction.

\section{Witness trees and the exchange inequality}\label{sec:state}

We first describe the representation maintained by the algorithm and the
inequality that makes local search useful. The representation follows the
witness-tree approach to Steiner tree; our modification concerns how its
potential changes when links are removed.

\subsection{Components, links, and costs}

Let \(G\) be a finite simple undirected input graph with nonnegative rational
edge costs, and let \(R\) be its set of terminals. For nonempty \(R\) contained
in one connected component, we may work in the complete shortest-path metric
on all vertices of that component; distinct vertices may have distance zero
before preprocessing. A metric edge is realized by a simple shortest path
in \(G\). Expanding such edges and deleting cycles never
increases cost. The algorithm handles disconnected and zero-cost instances
explicitly in Section~\ref{sec:algorithm}. Let \(m\) denote the number of
terminals.

A \emph{component} is a finite tree whose degree-one leaves are labeled by
distinct terminals. We use a binary representation: every vertex has degree
one or three, so each component has at least two leaves.
Degree-two vertices can be suppressed, vertices of higher degree can be split
using zero-cost edges, and an internal terminal can be represented by a
separate leaf attached by a zero-cost edge. Internal vertices may carry
repeated labels from the input graph. The representation therefore concerns
a tree together with its realization, rather than requiring its realization
to be an embedded subtree of \(G\).
Each component edge is realized by a simple path between its endpoint labels
in \(G\), using the empty path when the labels coincide; its cost is the cost
of that path. For a component \(T\), let \(c(T)\) be the sum of its edge
costs, counted separately even when their realizing paths overlap.

For the maintained-state definitions, assume \(R\) is nonempty.
The algorithm maintains a simple spanning tree \(S\) on \(R\).
Its edges are called \emph{terminal links} to distinguish them from component
edges. Each terminal link has an owning component copy, its endpoints are
distinct leaf terminals of that copy, and it is realized by the unique path
between those leaves. Component copies are
disjoint for purposes of accounting, even when their realizations share
edges of the input graph. A link retains its identity and owning copy when
an endpoint changes to another leaf terminal of that copy.

For a component edge \(e\), write \(c_e\) for its cost and \(m_e\) for the
number of current link paths that use it. For a nonnegative integer \(q\),
let \(H_q\) be the \(q\)-th harmonic number:
\[
 H_0=0,\qquad H_q=\sum_{j=1}^{q}\frac1j\quad\text{for positive }q.
\]
These equalities define the empty sum and the sum of the first \(q\)
reciprocals, respectively.
Define the total cost \(F\) of used component edges, the harmonic potential \(\Phi\), and the
cost share \(w(f)\) of a terminal link \(f\) by
\begin{equation}\label{eq:base}
 F=\sum_{e:m_e>0}c_e,\qquad
 \Phi=\sum_e c_eH_{m_e},\qquad
 w(f)=\sum_{e\text{ on the path of }f}\frac{c_e}{m_e}.
\end{equation}
The three equalities are definitions. The first sum includes precisely the
component edges used by at least one link, and every denominator in the
third sum is positive because that link uses the edge.
Every used edge contributes its full cost to the sum of the shares, so
\begin{equation}\label{eq:shares}
 \sum_{f\in S}w(f)=F.
\end{equation}
This equality follows by summing the \(m_e\) identical shares of each used
component edge.
The union of the used paths, with terminal leaves identified with \(R\)
and with all vertices of \(R\) included, connects all terminals because
\(S\) is a spanning tree. Internal vertices of different copies remain
distinct until projection. Its projection to \(G\) contains a feasible Steiner tree
of cost at most \(F\).

The harmonic potential pays for deleting links. Suppose an edge has load
\(q\), and \(l\) of its users are deleted. Here \(q\) is positive and \(l\)
is an integer between zero and \(q\). Then
\begin{equation}\label{eq:slack}
 H_q-H_{q-l}-\frac lq
 =\sum_{a=0}^{l-1}\left(\frac1{q-a}-\frac1q\right)\ge0.
\end{equation}
The equality expands the last \(l\) terms of the harmonic sum; for zero
deletions the sum is empty. The inequality holds term by term because
each remaining denominator is at most \(q\).
If at least two users are deleted, the excess is at least
\(1/(q-1)-1/q\), by retaining the summand with index one.
This excess will pay for some of our additional savings.

\subsection{Discount terms and link prices}

We modify \(\Phi\) by subtracting local discount terms.
An index \(i\) specifies a terminal link \(V_i\), a designated set of
links \(G_i\) containing \(V_i\), and a nonnegative rational amount \(b_i\).
Their construction is given in Section~\ref{sec:discount}.
The term indexed by \(i\) is initially active and is removed when an
exchange proposes to delete any link in \(G_i\).
Let \(\mathcal A\) be the finite current set of active indices.
Every designated link of an active term is still present in \(S\).
Define the modified potential and the price of a link \(f\) by
\begin{equation}\label{eq:prices}
 \Psi=\Phi-\sum_{i\in\mathcal A}\frac{b_i}{|G_i|},\qquad
 \pi(f)=w(f)+\sum_{i\in\mathcal A}b_i
 \left(\mathbf1_{\{f=V_i\}}-
       \frac{\mathbf1_{\{f\in G_i\}}}{|G_i|}\right).
\end{equation}
These equalities define the potential and prices. The first indicator
selects the distinguished link, while the second selects the designated
links that fund its additional price.
The prices can be negative. Their sum nevertheless has the exact identity
\begin{equation}\label{eq:price-total}
 \sum_{f\in S}\pi(f)=F.
\end{equation}
For each active index, the positive contribution is \(b_i\), and the
\(|G_i|\) negative contributions sum to the same amount. They cancel,
leaving \eqref{eq:shares}.

Choose a set \(Q\) of at least two terminals and a tree \(J\) of new links
on \(Q\). Let \(D\) be a proposed set of links of \(S\) such that
\((S\setminus D)\cup J\) is a spanning tree on \(R\). New links have fresh
identities, so parallel copies are distinguished; a feasible tree contains
neither loops nor parallel links. Write \(w(D)\) and \(\pi(D)\) for the sums
of the ordinary shares and prices, respectively, of the links in the original
\(D\), evaluated before the exchange.
Before accounting for the newly inserted component, the update must ensure
\begin{equation}\label{eq:spec}
 \Psi_{\mathrm{old}}-\Psi_{\mathrm{retained}}\ge\pi(D).
\end{equation}
This is the required exchange inequality. The retained potential uses the
unchanged old component costs, the updated routes of surviving old links,
and the retained active terms; it excludes the incoming component. The proof in
Section~\ref{sec:exchange} permits a different deletion set and endpoint
changes, provided that inserting the same \(J\) produces a spanning tree.

To see the purpose of the prices, let \(\mathcal I\) be the set of active
indices whose designated sets meet the proposed \(D\). Remove precisely
these terms. It is sufficient to prove
\begin{equation}\label{eq:sufficient}
 \Phi_{\mathrm{old}}-\Phi_{\mathrm{retained}}
 \ge w(D)+\sum_{\substack{i\in\mathcal A\\V_i\in D}}b_i.
\end{equation}
This sufficient inequality pays the ordinary shares and the full additional
amount of each distinguished link proposed for deletion.
Indeed, every removed term has at least one designated link in \(D\).
Consequently
\begin{align}
 \Psi_{\mathrm{old}}-\Psi_{\mathrm{retained}}
 &\ge w(D)+\sum_{\substack{i\in\mathcal A\\V_i\in D}}b_i
                   -\sum_{i\in\mathcal I}\frac{b_i}{|G_i|}\nonumber\\
 &\ge w(D)+\sum_{\substack{i\in\mathcal A\\V_i\in D}}b_i
                   -\sum_{i\in\mathcal I}
                        \frac{|D\cap G_i|b_i}{|G_i|}
 =\pi(D).\label{eq:sufficient-proof}
\end{align}
The first inequality substitutes \eqref{eq:sufficient} and subtracts the
removed discounts. The second uses nonnegativity and the presence of at
least one designated link in \(D\).
The equality is the definition of \(\pi\) in \eqref{eq:prices}.
The remaining obligation is to preserve every term that stays active.

\section{Constructing the discount terms}\label{sec:discount}

The construction uses a rooted binary component and a choice of one child
at each internal vertex. It produces a witness tree, a partition into
paths, and a collection of local discounts. The partition ensures that
the discounts can be used simultaneously.

\subsection{Chosen children and the tree of chains}

Root a component \(T\) at one of its terminal leaves. At each internal
vertex choose one of its two children. The \emph{representative} of a
vertex is the terminal reached by repeatedly following chosen children;
a leaf is its own representative. At each internal vertex insert one
terminal link between the representatives of its children. Also insert
a link from the root terminal to the representative of its child.

\begin{lemma}\label{lem:chosen-tree}
These links form a spanning tree on the leaves of \(T\).
The root edge of \(T\) has load one. At an internal vertex with incoming
load \(q\), the chosen child edge has load \(q+1\), and the other child
edge has load one.
\end{lemma}
\begin{proof}
The two child subtrees have disjoint leaf sets. By induction, the links
constructed within each subtree connect precisely its leaves without
a cycle. The link created at the parent joins the two trees, and the
root link finally attaches the root terminal.
All links entering an internal vertex continue toward its representative.
Its newly created link uses both child edges. Thus the chosen edge carries
the incoming users and one additional user, while the other edge carries
only the new link. This proves all assertions.
\end{proof}

Partition the component edges into maximal paths that begin with the
root edge or with an unchosen child edge and then follow chosen edges
to a leaf. We call these paths \emph{chains}; the one beginning with the
root edge is the \emph{root chain}.
The depth of an edge within its chain, counted from one, is its initial
load by Lemma~\ref{lem:chosen-tree}.
Every chain except the root chain has a unique parent: the chain containing
the edge entering the upper endpoint of its first edge.
These parent relations form a rooted tree, called the tree of chains.
They are acyclic because a parent begins closer to the root of \(T\),
and they connect every chain to the root chain. A chain's depth is its
distance from the root chain in this tree, starting at zero.

\subsection{The local configuration}

Consider an internal vertex \(u\) with incoming load one.
Let \(v\) be its chosen child and \(w\) its other child.
The following construction assumes that \(v\) is internal; a leaf \(v\)
contributes no discount term.
Write \(2p\) and \(2r\) for the costs of \(uv\) and \(uw\), respectively;
this notation defines their half-costs \(p\) and \(r\).

Let \(A\) and \(B\) be the paths from \(v\) through its chosen and other
child, respectively, to their representatives.
Define \(C\) and \(D'\) in the same way at \(w\).
Their representative terminals are denoted by
\(\alpha,\beta,\gamma,\zeta\), in that order.
If \(w\) is a leaf, let \(\gamma\) be that leaf and let \(C,D'\) be empty;
the fourth representative is then unnecessary.
Let \(\rho\) be the other endpoint of the unique link entering \(u\);
it lies outside the subtree rooted at \(u\).

The four relevant terminal links are
\[
 E=\{\rho,\alpha\},\qquad U=\{\alpha,\gamma\},\qquad
 V=\{\alpha,\beta\},\qquad W=\{\gamma,\zeta\}.
\]
These equalities name the incoming link and the links created at
\(u,v,w\), respectively. The last link is omitted when \(w\) is a leaf.
The nonempty paths \(A,B\) start at loads three and one, respectively.
When \(w\) is internal, the nonempty paths \(C,D'\) start at loads two
and one. Along each path the load increases by one per edge.

For a path \(P\) among these four, let \(P[j]\) be the cost of its edge
at position \(j\), with positions counted from zero; put zero at all
positions beyond the end. For a positive integer \(s\), define
\[
 a_s=\sum_{j\ge0}\frac{A[j]}{s+j},\qquad
 b_s=\sum_{j\ge0}\frac{B[j]}{s+j},\qquad
 c_s=\sum_{j\ge0}\frac{C[j]}{s+j},\qquad
 d_s=\sum_{j\ge0}\frac{D'[j]}{s+j}.
\]
The equalities define four path-cost profiles. Each sum ranges over all
nonnegative positions and is finite because of the zero padding.
The subscripted quantity \(b_s\) is distinct from the amount \(b\) of a
discount. Define the following abbreviations:
\begin{equation}\label{eq:local-quantities}
 a=a_2,\quad c=c_2,\quad h=a_2-a_3,\quad i=c_2-c_3,\quad
 X=p+a_3,\quad Y=r+c_3.
\end{equation}
These equalities introduce the indicated profiles, marginal differences,
and partial shares.
Initially the ordinary shares of the three internal links satisfy
\begin{equation}\label{eq:initial-shares}
 w(U)=p+2r+a_3+c_2,\qquad
 w(V)=a_3+b_1,\qquad
 w(W)=c_2+d_1.
\end{equation}
Each equality sums the edge shares along the corresponding route using
the initial loads. The last equality applies only when \(W\) is present.

\subsection{Designated links and the amount of a discount}

Fix the prefix length
\[
 L=12.
\]
This equality specifies the constant number of edges whose users will be
kept unchanged while a discount term is active.
The designated set \(G_u\) contains \(E,U,V\), and also \(W\) when present.
For each of the four paths, it additionally contains the link created at
the lower endpoint of each of its first \(L\) edges, whenever that endpoint
is internal. Let \(b_u\) be the amount associated with this choice of \(u\).

For the local formulas, write \(b\) for \(b_u\).
For a real number \(x\), write \([x]_+\) for its nonnegative part.
Define the tail cost, three auxiliary gains, and the amount \(b\) by
\begin{align}
 T_{\mathrm{tail}}
   &=\sum_{j\ge L}\bigl(A[j]+B[j]+C[j]+D'[j]\bigr),\nonumber\\
 s&=p+a-r-c+C[0]/6,\nonumber\\
 g_V&=p+2r+c-b_1,\qquad g_W=X+2r-d_1,\nonumber\\
 b&=\left[\min\{h,s,g_V,g_W\}-T_{\mathrm{tail}}\right]_+ .
 \label{eq:premium}
\end{align}
The first equality defines the total cost outside the designated prefixes;
its index range begins immediately after those prefixes.
The next three equalities define the gains needed by the different
exchange cases. The final equality defines the nonnegative amount \(b\).
We retain \(g_W\) in the minimum even when \(W\) is absent, which can
only reduce the discount. The associated potential term is \(-b/|G_u|\).
Only positive amounts are included.

The size of the designated set satisfies
\begin{equation}\label{eq:designated-size}
 3\le |G_u|\le4+4L=52.
\end{equation}
The first inequality counts the distinct links \(E,U,V\).
The second counts at most four displayed links and at most \(L\)
additional links on each of four paths.
The equality substitutes the selected prefix length.

\subsection{Disjoint supports and persistence}

The component edges involved at \(u\) belong to at most four chains:
the chain entering \(u\), the chain beginning with \(uw\), the chain
beginning with the first edge of \(B\), and, when present, the chain
beginning with the first edge of \(D'\).
They consist of a center chain, two of its children, and possibly one
grandchild. There is at most one possible center on each chain: the internal
vertex entered by its load-one edge, provided its chosen child is internal.

Select centers whose center chains have depths in one fixed residue
modulo three. Their chain sets are pairwise disjoint.
Indeed, incomparable centers have disjoint descendant sets, while
comparable selected centers are separated by at least three levels.
Choosing the residue maximizing the sum of positive amounts, with ties
broken arbitrarily, retains at least one third of that sum.
All its positive discounts are activated when
the component is inserted. No discounts are added to that component later.

A nonroot initial link is identified by the internal vertex that created it;
the root link is identified separately by the root terminal.
Such a nonroot initial link joins the representative of the chain through that vertex to the
representative of a child chain. Its route uses only those two chains.
The links \(U,V,W\), when present, join representatives of chains in the local configuration.
The incoming link \(E\) joins the center chain to its parent, unless it
is the root link. Every link in \(G_u\) uses an edge on one of the
configuration's chains. Therefore no internal link of a disjoint
configuration belongs to \(G_u\).

As long as the term at \(u\) is active, the loads of \(uv,uw\) and the
first \(L\) edges of \(A,B,C,D'\) retain their initial values.
The initial users of \(uv\) and \(uw\) are \(\{E,U\}\) and \(\{U\}\),
respectively.
For example, the users of the edge at position \(j\) on \(A\) initially consist of \(E,U,V\)
and the links created at the internal lower endpoints of its first \(j\) edges.
All such users on a designated prefix belong to \(G_u\).
The corresponding starting lists for \(B,C,D'\) are
\(\{V\},\{U,W\},\{W\}\).
Deleting any such user removes the term.

The only change of endpoints used below replaces
\(\{\rho,\alpha\}\) by \(\{\rho,\gamma\}\).
It removes precisely the route edges \(uv\) and \(A\), and adds precisely
\(uw\) and \(C\).
Thus an update in a disjoint configuration leaves route incidence on
these chains unchanged, including when a designated link has its other
endpoint elsewhere. The tails can lose users; their entire cost was
subtracted in \eqref{eq:premium}.
While a term is active, its local links \(E,U,V\), and \(W\) when present,
keep their initial endpoints, and surviving links of the same component copy
keep their initial route incidence on the configuration's chains.
Each copy's initial data and discount amounts remain
fixed; a copy is discarded only when it owns no surviving link.
Section~\ref{sec:exchange} verifies these invariants inductively for a complete
exchange. Copies without active discounts require only the ordinary routing
and ownership invariants.

\begin{lemma}\label{lem:potential-bounds}
For every maintained state,
\begin{equation}\label{eq:potential-bounds}
 F/2\le\Psi\le H_mF.
\end{equation}
The lower bound follows from the disjoint paths funding the discounts;
the upper bound follows from the number of terminal links.
\end{lemma}
\begin{proof}
For an active term, \(b\le h\le a_2\): the first inequality follows from
\eqref{eq:premium} and the nonnegative tail cost, and the second follows
from the nonnegativity of \(a_3\).
Thus its amount is at most the cost of \(A\).
The path \(A\) is fully used by the surviving distinguished link \(V\),
and these paths are edge-disjoint across active terms in the separate
accounting copies, even if their realizations overlap in \(G\).
Every designated set contains at least three links, so the sum of the
discounts is at most \(F/3\).
Every used edge has harmonic coefficient at least one. Subtracting the
discounts therefore leaves at least \(2F/3\), and hence at least \(F/2\).
There are \(m-1\) terminal links, by the spanning-tree invariant.
Thus every edge load is smaller than \(m\), and its harmonic coefficient
is at most \(H_m\). Subtracting nonnegative discounts proves the upper bound.
\end{proof}

\section{Simultaneous exchanges}\label{sec:exchange}

The discount terms are useful only if they remain valid throughout local
search. A favorable change for a single link is insufficient: a later
exchange can delete several links at once. The next lemma handles all
such deletions together.

\begin{lemma}[Exchange inequality]\label{lem:exchange}
Suppose a finite state is constructed and maintained as above.
For any proposed exchange \((D,J)\) from Section~\ref{sec:state},
a deterministic update produces a spanning tree after insertion of \(J\),
preserves the maintained-state invariants of the retained old components,
retains precisely the active terms whose
designated sets avoid the original \(D\), and satisfies \eqref{eq:spec} for
that \(D\). Its running time is polynomial in the binary encoding length
of the state and exchange.
\end{lemma}

\begin{proof}
We prove the sufficient harmonic decrease \eqref{eq:sufficient}.
For every active index whose distinguished link belongs to \(D\),
consider its local configuration.
The three cases below are exhaustive.
The first two keep the proposed deletion choices on the internal links.
The third changes those choices.

\paragraph{Case 1: another user of \(A\) is deleted.}
Suppose \(E\) or \(U\) also belongs to \(D\).
Each designated prefix edge of \(A\) then loses at least two users.
By \eqref{eq:slack}, the decrease beyond the ordinary shares is at least
\begin{equation}\label{eq:case-one}
 \sum_{j=0}^{L-1} A[j]\left(\frac1{2+j}-\frac1{3+j}\right)
 \ge h-T_{\mathrm{tail}}\ge b.
\end{equation}
The sum ranges over the designated prefix.
The first inequality discards the remaining nonnegative terms of \(h\),
whose sum is at most the tail cost.
The second follows from the definition of \(b\); for a positive amount,
each entry in its defining minimum exceeds the tail cost by at least \(b\).
Only positive discount terms are active.

\paragraph{Case 2: the incoming link can change its endpoint.}
Suppose \(E,U\) survive and \(W\) survives or is absent.
Replace the endpoint \(\alpha\) of \(E\) by \(\gamma\), moving it along
the retained terminal link \(U\).
This removes a use of \(uv\) and \(A\) and adds a use of \(uw\) and \(C\).

On \(uv\), the additional decrease is \(p\), because the proposed
deletions leave its two users in place before this endpoint change.
On the prefix edge at position \(j\) on \(A\), the initial load is \(3+j\), by the routing
construction. At least the distinguished link has already been proposed
for deletion. If \(l\) users of an edge of initial load \(q\) are proposed
for deletion, assume both are integers, with \(l\) at least one and \(q\)
at least \(l+1\). Removing one further user then contributes
\[
 H_q-H_{q-l-1}-l/q\ge1/(q-1).
\]
The inequality retains the additional marginal term after at least one
proposed deletion and pays the other \(l\) terms at their original
share \(1/q\). The surviving link \(E\) ensures that the additional
removal is feasible. Thus the designated part of \(A\) supplies its
contribution to \(a_2\).

The added use of \(uw\) costs \(r\), by its initial load one.
For a prefix edge of \(C\), let \(q\) be its positive integer initial load
and let \(l\) be its integer number of proposed deletions, between zero
and \(q\). Its contribution beyond the original
deletion shares is bounded by
\begin{equation}\label{eq:interference}
 H_q-H_{q-l+1}-l/q\ge
 \begin{cases}
 -1/(q+1),&l=0,\\
 -1/q,&l\ge1.
 \end{cases}
\end{equation}
The first case is the exact cost of adding one user without a deletion.
In the second case, the \(l-1\) removed harmonic terms each contribute
at least \(1/q\), leaving a loss of at most one original share.
The case conditions distinguish absence from presence of proposed deletions.
At the first edge of \(C\), both \(U\) and \(W\) survive, so no user is
proposed for deletion and the sharper loss is \(C[0]/3\).
The bound \(c_2\) would charge \(C[0]/2\), so we recover \(C[0]/6\).
If \(w\) is a leaf, \(C\) is empty and these contributions vanish.

On the tail of \(A\) we discard all extra saving.
On the tail of \(C\), an added user costs at most the edge cost,
even after other users have been deleted.
The total excess decrease is therefore at least
\begin{equation}\label{eq:case-two}
 p+a-r-c+C[0]/6-T_{\mathrm{tail}}
 =s-T_{\mathrm{tail}}\ge b.
\end{equation}
The equality substitutes the definition of \(s\).
The inequality uses the entry \(s\) in the minimum defining a positive \(b\).
The newly used route was already present along the surviving link \(U\).

\paragraph{Case 3: change the links chosen for deletion.}
Suppose \(E,U\) survive and both \(V,W\) belong to \(D\).
Instead of deleting \(V\) and \(W\), restore one of them and delete \(U\).
We choose which link to restore using the whole exchange, as described below.

Initially, \(g_V\) is the difference between the ordinary share of \(U\)
and that of \(V\), and \(g_W\) is the corresponding difference for \(W\),
by \eqref{eq:initial-shares}.
While the term has remained active, no user has been added to an edge of
these routes. Thus the current ordinary share of \(U\) has not decreased.
The ordinary shares of \(V,W\) can have increased only on their tails,
because the designated prefix loads have remained unchanged.
Each increase is at most \(T_{\mathrm{tail}}\), since an edge share
never exceeds its edge cost.
Restoring either of the two links and deleting \(U\) therefore increases
the total ordinary share of the deletion set by at least \(b\),
using the entries \(g_V,g_W\) in \eqref{eq:premium}.

\paragraph{Feasibility of all substitutions.}
The forest \(S\setminus D\) has exactly one terminal of \(Q\) in each
connected component. Connectivity after insertion of \(J\) requires
every component to meet \(Q\).
Moreover, the number of components is \(|Q|\), because inserting the
\(|Q|-1\) edges of \(J\) produces a tree.
There are exactly \(|Q|\) terminals in \(Q\), so every component contains
exactly one of them.

Orient each component toward its terminal in \(Q\).
For every configuration of Case~3, inspect the orientation of \(U\).
If \(U\) is directed from \(\alpha\) toward \(\gamma\), delete \(U\)
and restore \(V\), directed from \(\alpha\) toward \(\beta\).
Otherwise restore \(W\), directed from \(\gamma\) toward \(\zeta\),
and delete \(U\).
Make these substitutions simultaneously.
The triples of internal links are disjoint.
Each substitution replaces the unique outgoing edge of its tail by
another outgoing edge from that tail. Every nonroot still has outdegree
one and every root outdegree zero.
All retained and restored links belong to the original tree \(S\), so
the underlying graph is a forest.
Following outgoing edges must end at a root. Since each nonroot has
outdegree one, every component has exactly one root.
Inserting \(J\) again gives a spanning tree.

Next perform the endpoint changes of Case~2, one at a time.
Removing its incoming link \(E\) separates a tree into two components.
The vertices \(\alpha,\gamma\) remain in the same component because \(U\)
is retained. Reattaching \(E\) at \(\gamma\) reconnects the two components.
No other selected configuration uses this incoming link as an internal
link or as its own incoming link. These statements follow from the
disjoint chain sets: each internal link joins representatives of chains
within its own configuration, and each incoming link is associated with
the unique center chain that it enters.
Thus all required links remain available, in any order of these moves.

\paragraph{Additivity and persistence.}
Apply \eqref{eq:slack} first to the deletion set after the substitutions
of Case~3. Its ordinary share is at least the original \(w(D)\) plus all
Case~3 amounts.
The additional decreases of Cases~1 and 2 concern disjoint component
edges. Substitutions in Case~3 do not change route incidence on those
edges. The gains therefore add and prove \eqref{eq:sufficient}.

The only additional deletions are internal links of Case~3.
They do not belong to the designated set of a disjoint active term.
The endpoint changes in Case~2 keep link identities and leave every route
segment outside that configuration unchanged.
Consequently every term whose designated set avoids the original \(D\)
retains its validity. Remove precisely the terms whose designated sets
meet that \(D\).
Equation~\eqref{eq:sufficient-proof} now proves \eqref{eq:spec}.
All operations consist of testing membership, orienting a forest, and
changing specified routes; they take polynomial time.
\end{proof}

The lemma concerns one incoming tree \(J\) at a time. Its proof uses the
fact that every component of the retained forest has exactly one terminal
of \(Q\). The local search below preserves this scope.

\begin{paperalgorithm}{Updating an exchange}{alg:exchange}
\textbf{Input.} A maintained state on \(R\), a set \(Q\) of at least two
terminals, a proposed deletion set \(D\), and a tree \(J\) of fresh links
on \(Q\) satisfying the exchange hypothesis of Section~\ref{sec:state}.

\begin{enumerate}
\item Keep a copy of the original proposed set \(D\). Identify every
active term whose designated set meets \(D\), and every active term whose
distinguished link belongs to \(D\). Classify the latter terms into
Cases~1--3 using this original \(D\); keep these classifications unchanged.
\item Orient each component of \(S\setminus D\) toward its unique terminal
in \(Q\), the vertex set of \(J\).
\item Simultaneously for all terms of Case~3, delete \(U\) instead of
\(V\) if \(U\) is oriented from \(\alpha\) toward \(\gamma\), and instead
of \(W\) otherwise. Keep the other one of \(V,W\) deleted.
\item Delete the resulting set and insert \(J\).
For each term of Case~2, move the endpoint of its incoming link from
\(\alpha\) to \(\gamma\) along its retained \(U\).
\item Remove the terms identified in the first step.
Discard component copies that own no surviving link.
\end{enumerate}
\textbf{Output.} The updated terminal tree and the retained old component
state. The new component's own potential and discount terms are inserted
separately by the main algorithm.
\end{paperalgorithm}

\section{What near equality forces}\label{sec:stability}

We now prove that every component admits a fixed improvement over the
usual harmonic bound. The proof separates two possibilities. Either an
ordinary change of witness tree already decreases the potential, or the
absence of such a decrease forces inequalities that make the new
discount terms substantial.

For a binary component \(T\) with a fixed root terminal leaf, define
\(P(T)\) as the minimum initial modified
potential over the following finite family:
\begin{enumerate}
\item any spanning tree on its terminal leaves, with each link routed
along its unique path in \(T\), and with no discount terms;
\item any chosen-child routing of Section~\ref{sec:discount} for the fixed root, together
with all positive discount terms from one depth class modulo three
in its tree of chains.
\end{enumerate}
We call the states in these two families \emph{admissible initial states};
within this analysis, an admissible state means one of these initial states.
The first family will accommodate the changes used in the stability
argument. The second family supplies the discounts used by the algorithm.
Algorithm~\ref{alg:exchange} also applies to the first family: copies with
no discounts undergo only deletions, paid for by \eqref{eq:slack}.
Thus the same update handles any mixture of the two families.

In this section and the next two, normalize each positive component cost to
one; individual edge costs may still be zero. This is a scaling convention;
the zero-cost case needs no saving.
Choose the child at each internal vertex independently and uniformly,
and let \(\Phi_0\) be the resulting initial harmonic potential.
For an edge at ordinary depth \(d\), counting the root edge as depth one,
let \(q\) be its initial load. Its distribution satisfies
\begin{equation}\label{eq:load-distribution}
 \Pr(q\ge j)=2^{1-j}\quad(1\le j\le d),\qquad q\le d.
\end{equation}
The equality holds because the last \(j-1\) choices above the edge must
point toward it. The displayed range is exactly the number of available
ancestors, and the final bound follows because the load starts at one
and increases at most once per depth level.
Thus
\begin{equation}\label{eq:harmonic-bound}
 \mathbb E\Phi_0\le\sum_{j\ge1}\frac{2^{1-j}}j=\ln4.
\end{equation}
The inequality sums the load tails, weighted by reciprocal indices,
over all component edges of total cost one, and extends each finite
tail to all positive indices.
The equality is twice the power-series expansion of
\(-\ln(1-x)\) at \(x=1/2\); this substituted value lies within its
interval of convergence.

Define the deficit
\begin{equation}\label{eq:deficit}
 \Delta=\ln4-P(T)\ge0.
\end{equation}
The equality defines \(\Delta\). The inequality follows because the
random chosen-child witness belongs to the first family defining \(P(T)\),
so its expected potential is at least that minimum.
For any transformation of the random initial witness into an admissible
state, the expected decrease is at most \(\Delta\):
the final potential is pointwise at least \(P(T)\), and
\eqref{eq:harmonic-bound} bounds the expected starting value.

Shallow edges already create a deficit. Every edge at ordinary depth
at most six misses at least the seventh term of the infinite harmonic
expectation. That term is \(1/448\), by substituting seven in
\(2^{1-j}/j\). Therefore
\begin{equation}\label{eq:shallow}
 \sum_{e:\,\operatorname{depth}(e)\le6}c_e\le448\Delta.
\end{equation}
The inequality charges a deficit of at least \(c_e/448\) to each edge
in the displayed depth range and uses the bound on total expected deficit.

\subsection{Two families of changes}

For every internal vertex \(u\), let \(d(u)\) be the ordinary depth of
its incoming edge. Label its children \(v,w\) in a fixed order, before
making the random choice at \(u\).
Use the edge-cost notation \(2p,2r\) and the paths \(A,B,C,D'\) from Section~\ref{sec:discount}
with this fixed order: \(A,B\) still follow the chosen and other child
at \(v\), and \(C,D'\) do so at \(w\).
All these quantities depend only on choices strictly below \(u\).
For a leaf child set its path profiles to zero.
All vertex-indexed sums in this section range over internal vertices.

For a positive integer \(t\), define
\begin{equation}\label{eq:switch-difference}
 M_t(u)=\sum_{\ell=1}^{t}
 \left(\frac{2p}{\ell+1}+a_{\ell+2}
              -\frac{2r}{\ell+1}-c_{\ell+2}\right).
\end{equation}
This equality defines the difference between the two potential values
obtained by choosing \(v\) and choosing \(w\), conditional on incoming
load \(t\). The sum ranges over those \(t\) incoming users.
To verify the interpretation, retain the link \(U\).
It contributes one user to each upper edge and, together with the
lower branching link when present, two users to the first edge of
each representative path.
The incoming users all follow the chosen side. Summing their marginal
harmonic costs gives exactly the displayed expression.
Changing the choice can be realized by moving their endpoints one at
a time along \(U\).

There is a second useful change when the incoming load is four.
If \(w\) is chosen, move the \(\alpha\)-endpoint of \(V\) to \(\gamma\)
along \(U\). If \(v\) is chosen, use the reflected move.
Let their positive gains be
\begin{equation}\label{eq:rerouting-gains}
 R_v=[a-p-r/3-c_7]_+,\qquad
 R_w=[c-r-p/3-a_7]_+.
\end{equation}
These equalities define the gains after replacing a negative value by zero.
For the first move, removing the use of \(A\) saves \(a\);
adding a use of \(uv\), \(uw\), and \(C\) costs \(p\), \(r/3\), and
\(c_7\), respectively, from their current loads one, five, and six.
The reflected calculation exchanges the two sides.
When the relevant lower link is absent, its path profile is zero and
the corresponding displayed gain is zero as well.

\begin{lemma}[Stability inequalities]\label{lem:stability}
For each positive integer \(t\), the random choices satisfy
\begin{align}
 \sum_{u:\,d(u)\ge t}\mathbb E|M_t(u)|
      &\le2^{t+2}\Delta,\label{eq:stability-switch}\\
 \sum_{u:\,d(u)\ge4}\mathbb E(R_v+R_w)
      &\le64\Delta.\label{eq:stability-reroute}
\end{align}
The first inequality concerns changes at incoming load \(t\);
the second concerns the two single-link changes at incoming load four.
Both follow by packing compatible changes and comparing their expected
gain with the definition of \(\Delta\).
\end{lemma}

\begin{proof}
Fix \(t\). At every vertex of incoming load \(t\), consider switching
its choice if its current side is more expensive.
The gain is the absolute difference in \eqref{eq:switch-difference}.
For the second inequality, use instead the beneficial changes in
\eqref{eq:rerouting-gains} at incoming load four.
These are two separate arguments applied to the same distribution.

Each change affects the chain through its vertex and the child chain
starting with its unchosen edge.
A chain can be the first of these chains at most once, because its
incoming loads progress through consecutive positive integers.
It can be the child chain at most once, because it has a unique parent
edge in the tree of chains.
The proposed changes therefore correspond to edges of a subforest
of the tree of chains with maximum degree two.
Each component of that subforest is a path. Alternating its edges
partitions the changes into two matchings; taking the heavier matching
retains at least half the total gain.

All selected changes preserve a tree. Their connecting links \(U\)
remain available, since a different selected change has a disjoint
pair of chains and cannot change such a link.
A multiple-endpoint switch is performed one endpoint at a time along
its retained \(U\). Every such operation preserves connectivity and
acyclicity.
The route segments changed by different selected operations lie on
disjoint chains. Even if the opposite endpoints of a link are changed,
the affected route segments are disjoint.
Their gains therefore add. The final witness tree is admissible in
the first family defining \(P(T)\).

For a vertex included in the first sum, the probability of incoming
load exactly \(t\) is at least \(2^{-t}\), by
\eqref{eq:load-distribution}; at the boundary depth it is larger.
This event depends only on choices above \(u\) and is independent of
the choices at and below \(u\).
Conditional on all choices below \(u\), the more expensive side is
chosen with probability one half when the two sides differ.
Combining this probability with the matching loss gives expected
attainable gain at least
\[
 2^{-t-2}\sum_{u:\,d(u)\ge t}\mathbb E|M_t(u)|.
\]
This lower bound multiplies the incoming-load probability, the probability
of the more expensive side, and the retained half of the gains.
It is at most \(\Delta\), by the admissibility of the resulting witness.
Multiplying by \(2^{t+2}\) proves \eqref{eq:stability-switch}.

At incoming load four, averaging over the choice at \(u\) contributes
one half of \(R_v+R_w\). The same probability and matching argument
therefore gives expected gain at least one sixty-fourth of the second
sum. Its upper bound by \(\Delta\) proves
\eqref{eq:stability-reroute}.
\end{proof}

The packing is what makes the inequalities uniform in the component's
height. Summing local changes without controlling their overlap would
not give these bounds. At one fixed incoming load, the overlaps instead
form a collection of paths in the tree of chains.

\begin{figure}[!htbp]
\centering
\begin{tikzpicture}[
  x=1cm,y=1cm,
  chain/.style={rounded corners=2pt,draw=black,fill=white,
                inner xsep=5pt,inner ysep=3pt},
  unused/.style={draw=black!40,line width=.7pt,densely dotted},
  pair/.style={draw=black,line width=1pt},
  first/.style={draw=blue!60!black,line width=1.4pt},
  second/.style={draw=black,line width=1.1pt,densely dashed}
]
\node at (2.75,4.25) {Pairs of chains used at one fixed load};
\node at (10.1,4.25) {Two alternating matchings};
\node[chain] (c0) at (2,3.25) {$C_0$};
\node[chain] (c1) at (2,2.2) {$C_1$};
\node[chain] (c2) at (2,1.15) {$C_2$};
\node[chain] (c3) at (.5,.1) {$C_3$};
\node[chain] (c4) at (4.3,2.2) {$C_4$};
\node[chain] (c5) at (3.5,.1) {$C_5$};
\node[chain] (c6) at (3.5,-.95) {$C_6$};
\draw[pair] (c0)--(c1);
\draw[unused] (c0)--(c4);
\draw[pair] (c1)--(c2);
\draw[unused] (c2)--(c3);
\draw[pair] (c2)--(c5);
\draw[pair] (c5)--(c6);
\node[align=center] at (2.9,-1.8) {Solid pairs represent\\local changes.};
\node[chain] (p0) at (8,3.15) {$C_0$};
\node[chain] (p1) at (10,3.15) {$C_1$};
\node[chain] (p2) at (12,3.15) {$C_2$};
\node[chain] (p5) at (12,1.35) {$C_5$};
\node[chain] (p6) at (10,1.35) {$C_6$};
\draw[first] (p0)--(p1);
\draw[second] (p1)--(p2);
\draw[first] (p2)--(p5);
\draw[second] (p5)--(p6);
\draw[first] (8.15,.35)--(8.85,.35);
\node[anchor=west] at (9,.35) {first matching};
\draw[second] (8.15,-.2)--(8.85,-.2);
\node[anchor=west] at (9,-.2) {second matching};
\node[align=center] at (10.1,-1.8) {Choose the larger total gain\\on each path.};
\end{tikzpicture}
\caption{Packing changes at a fixed incoming load. The vertices
$C_0,\ldots,C_6$ stand for chains, each a maximal path of component edges that
follows chosen children. The left panel shows part of their rooted parent
tree. A solid edge identifies a profitable local change whose support uses its two
endpoint chains; a dotted edge belongs to the parent tree but to none of
the changes under consideration. At one fixed load, each chain is used at
most once as a continuing chain and at most once as a child chain. Thus the
solid edges form paths. The right panel separates one such path into two
matchings. Their total gains sum to the total gain on the path, so the better
matching retains at least half of that gain and has disjoint chain supports.}
\label{fig:chain-packing}
\end{figure}
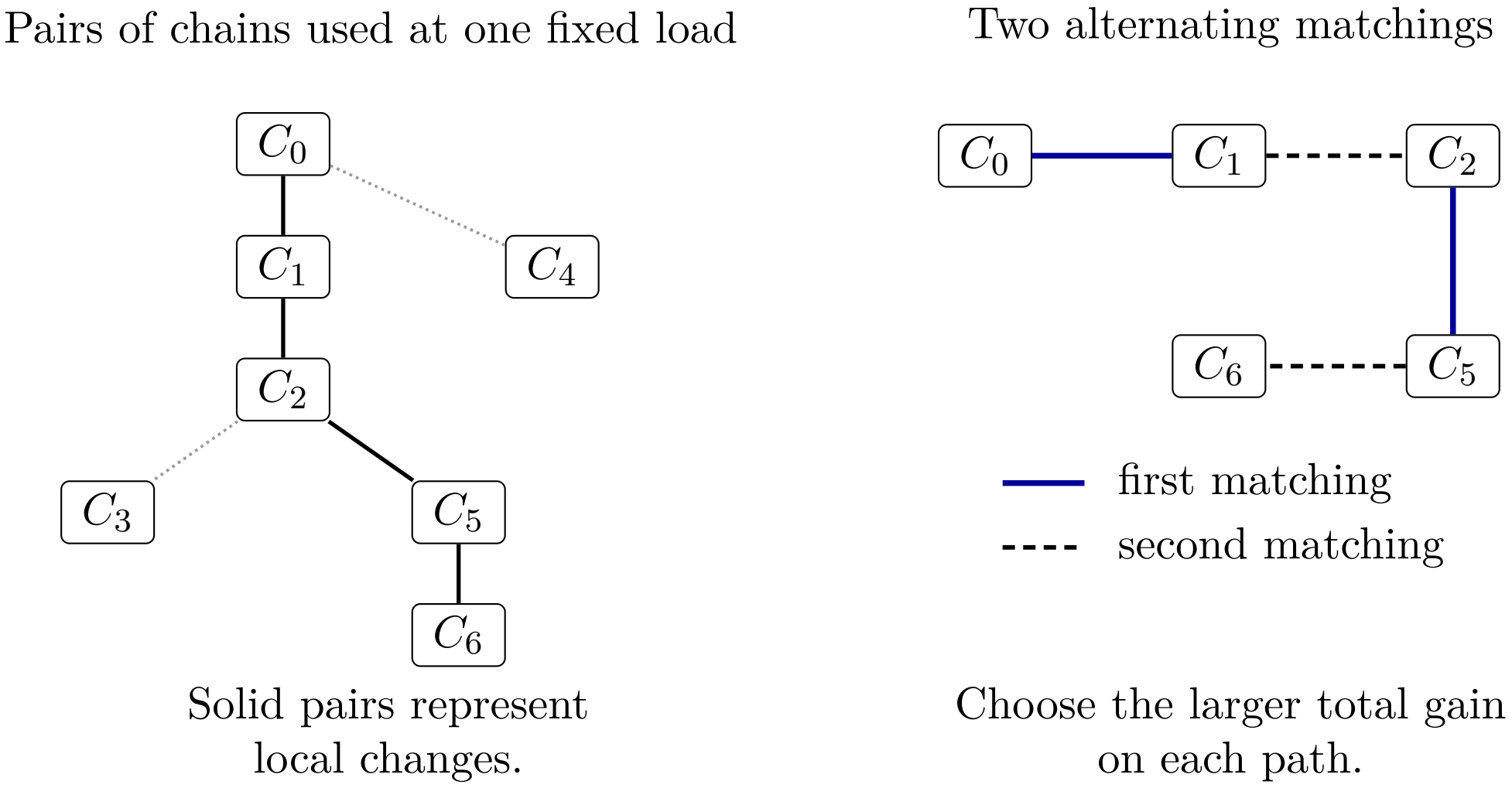

For the illustration in Figure~\ref{fig:chain-packing}, label seven example chains by \(C_0,\ldots,C_6\).

\section{From stability to a positive discount}\label{sec:premium}

The stability inequalities control the possible imbalance between the two
sides of a branch. We next show that, when these imbalances are small,
all three exchange cases can pay for the same discount.

Fix an internal vertex \(u\) whose ordinary depth is at least five.
For leaves, define all quantities \(M_t\) to be zero.
Let \(v,w\) be the fixed-order children of \(u\), and define
\begin{align}
 B_v&=7|M_1(v)|+3|M_2(v)|,\qquad
 B_w=7|M_1(w)|+3|M_2(w)|,\nonumber\\
 Z_u&=|M_1(u)|+|M_4(u)|+|M_5(u)|
          +R_v+R_w+B_v+B_w.\label{eq:error}
\end{align}
These equalities define a nonnegative error measuring the relevant
deviations from equality. The quantities \(B_v,B_w\) control the two
lower branches; the remaining terms control \(u\).
The total expected error satisfies
\begin{equation}\label{eq:error-total}
 \sum_{u:\,d(u)\ge5}\mathbb E Z_u
 \le(8+64+128+64+7\cdot8+3\cdot16)\Delta
 =368\Delta.
\end{equation}
The inequality applies \eqref{eq:stability-switch} with loads one, four,
and five at \(u\), applies \eqref{eq:stability-reroute}, and then applies
\eqref{eq:stability-switch} with loads one and two to the children.
Each child has only one parent, so no additional factor is required
for the last two contributions. The equality adds the six coefficients.

\begin{lemma}[Lower bound on the discount amount]\label{lem:premium}
Condition on the choices strictly below \(u\), and designate \(v\)
as the chosen child. With incoming load one at \(u\), compute the amount \(b\) from
\eqref{eq:premium}, assigning zero if \(v\) is a leaf. Then
\begin{equation}\label{eq:premium-lower}
 b\ge s/5-5Z_u-T_{\mathrm{tail}}.
\end{equation}
The inequality follows by bounding every entry in the minimum in
\eqref{eq:premium}. It holds equally with the two sides interchanged.
\end{lemma}

\begin{proof}
Write \(Z\) for \(Z_u\) within this proof.
The switch differences give
\begin{equation}\label{eq:two-identities}
 X-Y=M_1(u),\qquad
 p/3+a_7-r/3-c_7=M_5(u)-M_4(u).
\end{equation}
The first equality is the single term in \eqref{eq:switch-difference}
for incoming load one.
The second subtracts the first four terms from the first five,
leaving the marginal cost of the fifth incoming user.

The definition of \(R_v\), followed by the second identity, implies
\begin{equation}\label{eq:upper-a}
 a\le p+r/3+c_7+R_v\le4p/3+a_7+Z.
\end{equation}
The first inequality is the defining positive-part bound for \(R_v\).
For the second, substitute \(r/3+c_7\) from
\eqref{eq:two-identities}, and bound the resulting difference and
\(R_v\) by their summands in \(Z\).

For every nonnegative path position \(j\),
\[
 \frac{1/(2+j)-1/(7+j)}{1/(2+j)-1/(3+j)}
 =\frac{5(3+j)}{7+j}\ge\frac{15}{7}.
\]
The equality cancels the positive common factors.
The inequality follows by cross-multiplication: the coefficient of
\(j\) on the left is larger, and the constant terms agree.
Multiplying by the corresponding edge costs and using
\eqref{eq:upper-a} yields
\[
 p\ge\frac{45}{28}h-\frac34Z\ge\frac85h-Z.
\]
The first inequality rearranges the comparison between \(a-a_7\)
and \(h\); the second weakens both coefficients using nonnegativity
of \(h,Z\). The reflected argument gives
\begin{equation}\label{eq:half-costs}
 p\ge8h/5-Z,\qquad r\ge8i/5-Z.
\end{equation}
The first inequality repeats the bound just established for later use;
the second exchanges the two sides of the configuration.

We also need to relate the opposite half-cost \(r\) to \(h\).
The first identity in \eqref{eq:two-identities} gives
\[
 c=p+a_3-r-M_1(u)+i.
\]
This equality substitutes \(c_3=c-i\) in that identity; the substituted
relation is the definition of \(i\).
Combining it with the positive-part bound defining \(R_w\) gives
\begin{equation}\label{eq:opposite-cost}
 2r\ge i+\frac{2p}{3}+(a_3-a_7)-Z
       \ge i+\frac{2p}{3}+h-Z.
\end{equation}
The first inequality moves \(r\) to the left and bounds
\(M_1(u)+R_w\) by \(Z\).
For the second, the ratio of each coefficient in \(a_3-a_7\) to the
corresponding coefficient in \(h\) is \(4(2+j)/(7+j)\), which is at
least one for every nonnegative position.
Substituting the bound for \(p\) and discarding nonnegative \(i\)
therefore gives
\begin{equation}\label{eq:r-versus-h}
 r\ge31h/30-Z.
\end{equation}
The coefficient of \(h\) is half of \(1+16/15\).
The error coefficient obtained before weakening is \(5/6\), so replacing
it by one preserves the inequality.

The profiles on the other lower branches must also be controlled.
Term by term,
\[
 b_1-b_2\le3(b_2-b_3).
\]
For an edge at position \(j\), the ratio of the two coefficients is
\((3+j)/(1+j)\), which is at most three.
At the vertex \(v\), the definitions of the switch differences imply
\[
 |a_2-b_2|=|M_1(v)|,\qquad
 |a_2+a_3-b_2-b_3|=|M_2(v)|.
\]
The equalities are \eqref{eq:switch-difference} at \(v\), with the
common sign removed by absolute values if its fixed child order
differs from the chosen-child order.
Subtracting the two identities at the level of their signed differences
and applying the triangle inequality gives
\[
 |b_2-b_3-h|\le2|M_1(v)|+|M_2(v)|.
\]
The factor two arises from the two copies of \(a_2-b_2\) in that
subtraction.
Using these estimates to bound \(b_2\) and then \(b_1-b_2\) yields
\begin{equation}\label{eq:other-profiles}
 b_1\le a+3h+B_v,\qquad d_1\le c+3i+B_w.
\end{equation}
The first inequality uses one copy of \(|M_1(v)|\) to bound \(b_2-a\)
and three copies of the preceding error bound; their coefficients are
seven and three, exactly those defining \(B_v\).
The second inequality is the reflected calculation at \(w\).
For a leaf child all its profiles vanish, so the corresponding bound
remains valid.

We can now bound the two substitution gains:
\begin{align}
 g_V&\ge2p+r+i-4h-Z\ge7h/30-4Z,\label{eq:gain-v}\\
 g_W&\ge3r-4i-Z\ge r/2-7Z/2\ge31h/60-4Z.
 \label{eq:gain-w}
\end{align}
For the first inequality in \eqref{eq:gain-v}, substitute
\eqref{eq:other-profiles} and the identity
\(c-a=p-r-M_1(u)+i-h\), which follows by subtracting the definitions
of \(X,Y,h,i\). The second inequality uses \eqref{eq:half-costs},
\eqref{eq:r-versus-h}, and nonnegative \(i\).
For the first inequality in \eqref{eq:gain-w}, substitute
\eqref{eq:other-profiles} and the first identity in
\eqref{eq:two-identities}.
The next inequality uses \(i\le5(r+Z)/8\), obtained by rearranging
the second inequality in \eqref{eq:half-costs}.
The last uses \eqref{eq:r-versus-h}.

Finally,
\begin{equation}\label{eq:s-versus-h}
 s=M_1(u)+h-i+C[0]/6\le h+Z.
\end{equation}
The equality substitutes the definitions of \(s,X,Y,h,i\).
The inequality uses \(i\ge C[0]/6\), since that is the first
nonnegative term of \(c_2-c_3\), and then bounds \(|M_1(u)|\) by \(Z\).

When \(s\) is positive, \eqref{eq:s-versus-h} and
\eqref{eq:gain-v}--\eqref{eq:gain-w} imply that each of
\(h,s,g_V,g_W\) is at least \(s/5-5Z\).
For \(h\), substitute \(h\ge s-Z\); for \(g_V\), the resulting
coefficients are \(7/30\) and \(127/30\); for \(g_W\), they are
\(31/60\) and \(271/60\).
In each case the coefficient of \(s\) is at least one fifth and
the negative coefficient of \(Z\) is at most five.
The entry \(s\) itself satisfies the same bound by nonnegativity of \(Z\).
Subtracting the tail cost and taking a positive part proves
\eqref{eq:premium-lower}.
When \(s\) is nonpositive, the right-hand side is nonpositive, so the
inequality follows from nonnegativity of \(b\).
If \(v\) is a leaf, \(h\) vanishes and \eqref{eq:s-versus-h} bounds
\(s\) by \(Z\); assigning zero to \(b\) again satisfies the claim.
\end{proof}

\section{A uniform improvement for every component}\label{sec:uniform}

We now combine the local lower bound with the stability inequalities.
The averaging argument converts the first edges of the representative
paths into a constant fraction of the component cost.

\begin{proposition}[Component guarantee]\label{prop:component}
Every binary component \(T\) with nonnegative rational edge costs and a
fixed root terminal leaf has an admissible initial state attaining \(P(T)\),
maintainable by Algorithm~\ref{alg:exchange}, and satisfying
\begin{equation}\label{eq:component-guarantee}
 P(T)\le\left(\ln4-\frac1{300000}\right)c(T).
\end{equation}
The inequality follows by averaging the discounts and using stability
to charge their error terms, as proved below. The minimum is attained because
the admissible family is finite. A fresh component copy satisfies the same
invariants when a feasible proposed exchange inserts its initial link tree.
\end{proposition}

\begin{proof}
Continue with the normalization of Section~\ref{sec:stability}.
Fix \(u\) at ordinary depth at least five and condition on the choices
strictly below it. Temporarily impose incoming load one and average
over the two choices at \(u\).
The two values of \(s\) sum to \((A[0]+C[0])/6\), because the
half-cost and full-profile differences cancel under reflection.
The error \(Z_u\) and the tail cost are invariant under that reflection.
Lemma~\ref{lem:premium} therefore gives conditional mean amount at least
\begin{equation}\label{eq:mean-amount}
 \frac{A[0]+C[0]}{60}-5Z_u-T_{\mathrm{tail}}.
\end{equation}
The denominator is the product of six from the sum of the two \(s\)
values, two from averaging, and five from the lemma.

Let \(J_u\) be the sum of the costs of the edges joining the two children
of \(u\) to their children. Averaging over the choices at those children
selects each such edge with probability one half.
Thus the expected value of \(A[0]+C[0]\) is \(J_u/2\).
Each edge of ordinary depth at least seven belongs to exactly one such
sum for a vertex \(u\) of depth at least five.
By \eqref{eq:shallow},
\begin{equation}\label{eq:grandchildren}
 \sum_{u:\,d(u)\ge5}J_u\ge1-448\Delta.
\end{equation}
The inequality subtracts the total cost at depths at most six from
the normalized total cost one.

The tail losses are also summable without a height factor.
Fix a path position \(j\). A component edge can appear at that position
in the four paths of at most one ancestor \(u\).
After the first branch edge, its path must follow \(j\) successive
chosen children; hence its inclusion probability is \(2^{-j}\).
Both first branches are included in the four paths, so no additional
factor is lost there. Consequently
\begin{equation}\label{eq:tail}
 \sum_{u:\,d(u)\ge5}\mathbb E T_{\mathrm{tail}}(u)
 \le\sum_{j\ge12}2^{-j}=\frac1{2048}.
\end{equation}
The inequality sums the inclusion probability times the total edge cost
one at each tail position. The equality evaluates the geometric series
starting at the designated prefix length.

The probability of incoming load one is at least one half and is
independent of all choices at and below \(u\).
Since every amount is nonnegative, \eqref{eq:mean-amount},
\eqref{eq:grandchildren}, \eqref{eq:error-total}, and \eqref{eq:tail}
give expected total amount before selecting a depth class at least
\begin{equation}\label{eq:total-amount}
 \frac12\left(\frac{1-448\Delta}{120}
                    -1840\Delta-\frac1{2048}\right).
\end{equation}
The factor one half uses the incoming-load event.
The first term averages the two lower child choices, the second
multiplies the error bound \(368\Delta\) by five, and the last term
is the tail bound.

Choose the best of the three depth classes in the tree of chains.
Its discounts retain at least one third of the total amount, divided
by at most 52 links per term.
The expected decrease from \(\Phi_0\) to this admissible state is at
most \(\Delta\), by \eqref{eq:deficit}.
Multiplying the resulting inequality by 312 and collecting the
coefficients of \(\Delta\) gives
\begin{equation}\label{eq:delta-final}
 \left(312+1840+\frac{448}{120}\right)\Delta
       \ge\frac1{120}-\frac1{2048}.
\end{equation}
Here 312 is the product of the incoming-load factor two, the three
depth classes, and the maximum set size 52.
The remaining coefficients come from \eqref{eq:total-amount}.
Solving this inequality yields
\begin{equation}\label{eq:explicit-deficit}
 \Delta\ge\frac{241}{66224128}>\frac1{300000}.
\end{equation}
The first bound divides by the positive coefficient in
\eqref{eq:delta-final} and reduces the resulting rational number.
The strict inequality follows by cross-multiplication:
\(241\cdot300000>66224128\), since the left side is \(72300000\).
The definition of \(\Delta\) proves the normalized claim.
Multiplying all costs by \(c(T)\) gives
\eqref{eq:component-guarantee}; a zero-cost component satisfies it directly.
\end{proof}

The conclusion is uniform over component size, shape, depth, and edge
costs. The constants arise from a fixed prefix length and two elementary
packing arguments. No assumption that the edge costs are comparable
enters the proof.

\section{The algorithm and the approximation guarantee}\label{sec:algorithm}

The preceding proof is existential only in its choice of an initial
witness for a component. Restricting components to a fixed number of
terminals permits exhaustive enumeration of every choice used in that
proof. The resulting local search is deterministic.

\subsection{Preprocessing and parameter choices}

If the original terminal set is empty or a singleton, return the immediate
zero-cost solution. Otherwise test whether the terminals lie in one connected component of the input
graph. If they do not, report infeasibility. Otherwise discard the other
connected components. Contract each connected component of zero-cost
edges and merge terminal copies that coalesce. Discard loops and retain a
minimum-cost edge between each pair of contracted vertices, recording its
original edge. If at most one terminal remains, take a spanning tree of its
zero-cost component and prune nonterminal leaves to obtain a zero-cost solution.
In all other cases take the shortest-path metric on the remaining
vertices; distances between distinct vertices are strictly positive and
rational. Let \(n\) be its number of vertices, retain \(R\) for its
terminal set, and retain \(m\) for the number of those terminals.
Let \(\OPT\) be the optimum cost for this instance, which equals the
original optimum after expanding the contractions.
It is positive in the case now under consideration.

Let \(\eta\) be the local-search tolerance, let \(k\) be the maximum
number of terminals in an enumerated component, and let \(\lambda\)
be the coefficient of the component guarantee. Fix
\begin{equation}\label{eq:parameters}
 \eta=10^{-7},\qquad k=2^{10000000},\qquad
 \lambda=\ln4-\frac1{300000}.
\end{equation}
The first equality sets the allowed error in local optimality.
The second bounds the relative loss from restricting components by
\(10^{-7}\), using the classical restriction bound stated below.
The third is the coefficient proved in Proposition~\ref{prop:component}.
The algorithm never needs to compare a rational number with \(\lambda\).

For a terminal subset \(Q\), let \(c(Q)\) denote the minimum cost of a
tree connecting \(Q\) in the metric, allowing additional Steiner vertices.
For at most one terminal, this cost is zero by convention.
We use the following classical restriction bound, stated in the form
of Traub and Zenklusen~\cite[Theorem~7.1]{tzjournal}.
Borchers and Du~\cite{bd} determine the corresponding exact restriction
ratios.

\begin{theorem}[Restriction to bounded components]\label{thm:restriction}
For every integer \(k\) of at least two, there is a connected collection
\(\mathcal Q\) of terminal subsets, each containing between two and \(k\)
terminals, for which
\begin{equation}\label{eq:restriction}
 \sum_{Q\in\mathcal Q}c(Q)
 \le\left(1+\frac1{\lfloor\log_2 k\rfloor}\right)\OPT.
\end{equation}
This inequality is the restriction bound in the cited form.
Connectedness means that the incidence graph between terminals and
subsets is connected.
\end{theorem}

With the chosen \(k\), the factor in \eqref{eq:restriction} is
\(1+\eta\), by substituting \eqref{eq:parameters}.
This is the only approximation loss incurred in restricting component
size.

\subsection{Enumerating a component and its initial state}

For each subset \(Q\) of \(R\) containing between two and
\(\min\{k,m\}\) terminals, enumerate binary tree topologies on its
labeled leaves and all assignments of metric vertices to the internal
vertices. Such a topology has \(|Q|-2\) internal vertices, by counting
degrees in the tree. Repeated labels are allowed, and each abstract edge
costs the metric distance between its labels, including zero for equal labels.
A minimum-cost connecting tree can be pruned, split, and suppressed into
one of these representations without increasing cost.
Conversely, each representation realizes a connected subgraph spanning
\(Q\). Choose a cheapest representation, denoted \(T_Q\), and fix one of
its terminal leaves as the root. Its cost is \(c(Q)\), by the two preceding
comparisons.

Enumerate all spanning trees on \(Q\), with no discounts, for the first
family defining \(P(T_Q)\), and all chosen-child routings for this fixed
root and three depth classes in the tree of chains for its second family.
In the second family activate all positive discounts in the selected class.
For each candidate compute its exact rational initial potential.
Choose a minimum, denote its terminal link tree by \(J_Q\), and let
\(P_Q\) be its initial modified potential.
Proposition~\ref{prop:component} gives
\begin{equation}\label{eq:chosen-component}
 P_Q\le\lambda c(Q).
\end{equation}
The inequality applies to the minimum-cost representation \(T_Q\);
the enumeration selects the minimum of the finite family used in
that proposition.
These choices are made once, before local search. Every insertion
uses a fresh copy.

\subsection{The search rule}

Initialize \(S\) with a minimum spanning tree on the terminals in the
metric. Assign each link a separate two-leaf component copy; no discount terms
are initially active.
At a current state, compute the possibly negative prices \(\pi\).
For each enumerated terminal set \(Q\), define
\begin{equation}\label{eq:best-deletion}
 d(Q)=\max\{\pi(D):D\subseteq S,\ (S\setminus D)\cup J_Q
                         \text{ is a spanning tree}\}.
\end{equation}
This equality defines the largest deletion price for inserting \(J_Q\),
with copies of links distinguished; the maximum has no zero floor.
For any tree on \(Q\), a deletion set is feasible if and only if every
component of \(S\setminus D\) contains exactly one terminal of \(Q\).
Necessity follows from connectivity and the number of inserted links;
contracting the components proves sufficiency.
The feasible family is nonempty: root \(S\) at a terminal of \(Q\) and
delete the parent edge of every other terminal in \(Q\).
Enumerating all sets of \(|Q|-1\) links and testing this condition
therefore computes the maximum, even with signed prices.

Perform an update whenever some \(Q\) satisfies
\begin{equation}\label{eq:search-test}
 d(Q)-P_Q\ge\eta F/m.
\end{equation}
This inequality is the stopping test: it requires enough potential
decrease to obtain a polynomial number of iterations.
Use a maximizing deletion set, apply Algorithm~\ref{alg:exchange},
and activate the chosen initial terms of the fresh component copy.
If no such \(Q\) exists, stop.

\begin{paperalgorithm}{Local search with adaptive witness trees}{alg:main}
\textbf{Input.} A finite simple undirected graph with nonnegative rational edge costs
and a specified terminal set.

\begin{enumerate}
\item Perform the preprocessing above and handle the immediate
infeasible and zero-cost cases.
\item Fix the parameters in \eqref{eq:parameters}.
For every subset \(Q\) of \(R\) containing between two and
\(\min\{k,m\}\) terminals, enumerate its component \(T_Q\), initial
witness \(J_Q\), potential \(P_Q\), and discount terms.
\item Initialize the terminal minimum spanning tree as described above.
\item Compute \(F\), all link prices, and every maximizing deletion
set in \eqref{eq:best-deletion}.
If no set passes \eqref{eq:search-test}, proceed to the final step.
\item Choose a passing \(Q\), use a fresh copy of its selected component,
and execute Algorithm~\ref{alg:exchange}. Activate the new component's
initial discount terms. Return to the preceding step.
\item Expand the used component edges along shortest paths in the contracted
graph and lift each contracted edge to its recorded minimum-cost original edge.
Restore the zero-cost components containing original terminals or visited by
these paths, take a spanning tree of the connected union, and prune
nonterminal vertices of degree at most one. Return that tree.
\end{enumerate}
All enumerations, ties, and allocations of fresh link identities use fixed
orders. The only random choices
in the paper are in the proof that an enumerated component state has
small potential.
\end{paperalgorithm}

\subsection{Comparing a local optimum with a restricted solution}

We include the block exchange argument to make explicit why negative
prices cause no difficulty. The argument is the graphic version of
the block exchange property used in
\cite[Lemma~7.6]{tzjournal}.

First choose a collection satisfying Theorem~\ref{thm:restriction} with
the parameter \(k\) in \eqref{eq:parameters}; its total connecting cost is
at most \((1+\eta)\OPT\) by \eqref{eq:restriction}.
Take a spanning tree of its connected incidence graph, replace every terminal
subset by its remaining neighbors, and discard subset nodes of degree
one. This preserves connectivity on the terminals and cannot increase
any connecting cost, so the same total-cost bound holds for the resulting
collection \(\mathcal Q\). Every remaining subset is in the enumerated range.
The resulting incidence graph is a tree and satisfies
\begin{equation}\label{eq:incidence-count}
 \sum_{Q\in\mathcal Q}(|Q|-1)=m-1,\qquad
 |\mathcal Q|\le m-1.
\end{equation}
The equality counts edges in the bipartite incidence tree.
The inequality follows because every remaining subset contains at least
two terminals and thus contributes at least one to the sum.
For any preselected trees \(J_Q\), their union, with copies distinguished,
is itself a terminal spanning tree: it is connected by the incidence
tree and has exactly \(m-1\) edges by the displayed equality.
The trees \(J_Q\) are pairwise edge-disjoint, since two distinct subsets
cannot share two terminals in an incidence tree.

\begin{lemma}[Block exchange]\label{lem:block-exchange}
For the collection and trees above, there is a partition of the links of
\(S\) into nonempty sets \(D_Q\), indexed by \(\mathcal Q\), such that
\((S\setminus D_Q)\cup J_Q\) is a spanning tree on \(R\) for every \(Q\).
\end{lemma}
\begin{proof}
Orient all links arbitrarily and represent them by vertex-edge incidence
columns with one common vertex row removed.
The columns of \(S\) form a basis.
Express the columns of the other terminal tree, the union of the \(J_Q\),
in this basis. The resulting square matrix is nonsingular because
those columns also form a basis.

Expand its determinant by the groups of columns belonging to the \(J_Q\).
Each summand is, up to a sign, a product of square minors on disjoint
row sets that partition the rows.
Since the determinant is nonzero, one such summand is nonzero.
Rows in this coordinate matrix are indexed by the basis links of \(S\).
Use the selected row sets as the corresponding link sets \(D_Q\).
Each has \(|Q|-1\) links, the positive number of columns in its block.
Each corresponding minor is nonsingular, which means that replacing
those basis columns of \(S\) by the columns of \(J_Q\) preserves a basis.
For an incidence matrix, such a basis is precisely a spanning tree.
The argument permits distinct copies of parallel links.
\end{proof}

At termination, use this partition and the exact price identity:
\begin{align}
 F&=\sum_{Q\in\mathcal Q}\pi(D_Q)
       \le\sum_{Q\in\mathcal Q}d(Q)\nonumber\\
  &\le\sum_{Q\in\mathcal Q}P_Q+\eta F
       \le\lambda(1+\eta)\OPT+\eta F.
 \label{eq:local-optimum}
\end{align}
The equality uses the partition and \eqref{eq:price-total}.
The first inequality uses feasibility of each block in
\eqref{eq:best-deletion}.
The next inequality uses failure of the search test for every \(Q\)
and the bound on the number of sets in \eqref{eq:incidence-count}.
The last uses \eqref{eq:chosen-component} and the restriction bound.
No step requires individual prices to be nonnegative.

\subsection{The final constant and termination}

Rearranging \eqref{eq:local-optimum} gives
\begin{equation}\label{eq:ratio}
 F\le\lambda\frac{1+\eta}{1-\eta}\OPT
   <\left(\ln4-3\cdot10^{-6}\right)\OPT.
\end{equation}
The first inequality moves \(\eta F\) to the left and divides by
the positive number \(1-\eta\).
For the second, the increase over \(\lambda\) is
\(2\lambda\eta/(1-\eta)\), obtained by subtracting \(\lambda\)
from that coefficient.
It is smaller than \(3\cdot10^{-7}\), using
\(\lambda<\ln4<1.4\) and the chosen value of \(\eta\);
the first comparison follows from \eqref{eq:parameters}, and the second
is the elementary numerical bound on \(\ln4\).
The component saving exceeds \(3\cdot10^{-6}\) plus this error because
\(1/300000-3\cdot10^{-7}>3\cdot10^{-6}\), by multiplication by
\(30000000\).
Thus the output cost, which is at most \(F\), has the claimed factor.

Every performed exchange decreases \(\Psi\) by at least
\begin{equation}\label{eq:progress}
 \eta F/m\ge\frac{\eta}{mH_m}\Psi.
\end{equation}
The guaranteed decrease is the search test and
Lemma~\ref{lem:exchange}, after paying the inserted component's
potential \(P_Q\). The inequality is the upper bound in
Lemma~\ref{lem:potential-bounds}.

The initial terminal minimum spanning tree costs at most \(2\OPT\):
doubling an optimum Steiner tree gives a closed traversal, and
shortcutting in the metric gives a connected terminal tour of at most
that cost. A terminal minimum spanning tree is no more expensive.
Initially \(\Psi\) equals this cost, since every component has one
edge of load one and no discount.
Throughout the search, \(\Psi\) is at least \(\OPT/2\), by
Lemma~\ref{lem:potential-bounds} and feasibility of the accounted
solution.
Each update multiplies the potential by at most
\(1-\eta/(mH_m)\), by \eqref{eq:progress}.
The number of updates is therefore at most
\begin{equation}\label{eq:iterations}
 \left\lceil \frac{mH_m}{\eta}\ln4\right\rceil+1.
\end{equation}
This upper bound follows by comparing the initial and final potential,
whose ratio is at most four, and using
\(1-x\le e^{-x}\) for \(x\) between zero and one.
That inequality follows from concavity of \(\ln(1-x)\), or equivalently
by integrating its derivative bound.
Here the relevant \(x\) is \(\eta/(mH_m)\), which lies in that interval
by the positive tolerance and the presence of at least two terminals.

\subsection{Running time and exact computation}

For each fixed \(k\), the number of terminal subsets, binary topologies,
internal labels, witness trees, and candidate deletion sets is bounded
by a computable function of \(k\) times \(n^{O(k)}\).
Every candidate is tested by finite tree computations and exact rational
arithmetic. In particular, computing \eqref{eq:best-deletion} does not
require a nonnegative-weight assumption or a separate optimization oracle.

There are at most \(m-1\) nonempty component copies, because each copy
owns a surviving terminal link. Each copy starts with at most \(k-1\)
links and never acquires additional links; changes only delete links
or change their endpoints within that component. Thus every edge load is
at most \(k-1\). There are at most \(m-1\) active terms, since their
distinguished links are distinct and survive while those terms are active.
All paths, original discount amounts, designated sets, and currently
active indices can therefore be stored explicitly.

Prices and potentials are recomputed from these quantities and the
metric costs. With a common denominator for the input costs, the
additional denominators divide products of factorials of integers
bounded by a constant multiple of \(k\), together with the fixed
denominators of the tolerance and discount formulas and the factor \(m\)
in the search threshold.
The path lengths, loads, and designated-set sizes supply these bounds.
No recurrence repeatedly multiplies old rational values:
each quantity is evaluated from the original component costs and
the current finite combinatorial state.
Consequently, for the fixed parameters in \eqref{eq:parameters}, one
polynomial in the binary input length bounds the maintained state size and
the bit lengths of all recomputed costs, potentials, discounts, signed prices,
deletion maxima, and search thresholds.
The iteration bound \eqref{eq:iterations} and the enumerations therefore yield
a single deterministic polynomial-time algorithm. Fresh identifiers can be
allocated consecutively and have polynomial bit length by the same iteration
bound. The fixed exponent is large.

\begin{proof}[Proof of Theorem~\ref{thm:main}]
The preprocessing preserves the optimum and handles the exceptional
cases. Lemma~\ref{lem:exchange} preserves the terminal-tree invariant
under every update. The preceding termination argument proves that
Algorithm~\ref{alg:main} reaches a state satisfying the local-optimum
inequalities in polynomial time.
Equation~\eqref{eq:ratio} bounds its accounted cost, and expanding the
used edges, taking a spanning tree, and pruning do not increase that cost.
Thus its returned Steiner tree has the stated approximation factor.
\end{proof}

\section{Further improvements}

The proof was organized around the simplest uniform saving.
Two conservative choices are particularly visible: each term reserves
the full cost of its path tails, and its discount is divided among as
many as 52 designated links.
More refined accounting can reduce the discount only when an additional
user disappears, charging that reduction to the harmonic decrease of
the same exchange. Packing several kinds of local changes together
can also retain a larger fraction of their combined gain.
The separate analysis of packed exchanges~\cite{packed} develops these
refinements and gives, in particular, a saving exceeding \(0.00014\)
below \(\ln4\). We have kept their additional accounting out of the
present proof: the main conclusion already follows from the fixed
positive saving in Theorem~\ref{thm:main}.
The \(\ln4\) benchmark is therefore not the optimal approximation
threshold for Steiner tree.

\paragraph{AI Use Statement.}
OpenAI Astra assisted in developing the arguments and in preparing and
revising the exposition of this manuscript through interaction with the author. Providing Astra with recent breakthrough papers on Steiner forest and leveraging their key ideas were instrumental in breaking the longstanding $\ln(4)$ approximation barrier for Steiner tree. Lean files formalizing
the main theorem are available on GitHub at \url{https://github.com/hajiaghayi/Steiner}.

\bibliographystyle{plain}
\bibliography{steiner_tree_below_ln4}
\end{document}